\pdfoutput=1
\documentclass[aps,prl,twocolumn,floatfix,superscriptaddress,amsmath,amssymb,10pt]{revtex4-2}

\usepackage[pdftex,colorlinks,citecolor=blue,linkcolor=blue,urlcolor=blue]{hyperref}
\usepackage{graphicx}
\usepackage{booktabs}
\usepackage{xcolor}
\usepackage{amsmath}
\usepackage{amssymb}
\usepackage[utf8]{inputenc}
\usepackage{xspace}
\usepackage{physics}
\usepackage[separate-uncertainty=true,multi-part-units=single]{siunitx}
\usepackage[version=4]{mhchem}
\usepackage{ragged2e}
\usepackage{bm}
\usepackage{array}
\usepackage{cancel}

\begin{document}

\title{Spin Shift Currents in Correlated Rhombohedral Graphene}
\author{Jiangxu Li}
\affiliation{Department of Physics, University of Texas at Dallas, Richardson, Texas 75080, USA}

\author{Praveen Pai}
\affiliation{Department of Physics, University of Texas at Dallas, Richardson, Texas 75080, USA}

\author{Chiho Yoon}
\affiliation{Department of Physics, University of Texas at Dallas, Richardson, Texas 75080, USA}

\author{Fengnian Xia}
\affiliation{Department of Electrical Engineering, Yale University, New Haven, Connecticut 06511, USA}

\author{Fan Zhang}
\email{e-mail: zhang@utdallas.edu}
\affiliation{Department of Physics, University of Texas at Dallas, Richardson, Texas 75080, USA}

\begin{abstract} 
{Generating pure spin currents optically without spin–orbit coupling (SOC) or magnetic atoms remains a fundamental challenge in spintronics, 
while the nonlinear optical properties of rhombohedral graphene (RG) remain largely unexplored. 
Here, we predict an intrinsic spin shift current in charge-neutral RG, 
arising from electronic correlations without requiring SOC or magnetic atoms. 
We identify three distinct optical responses across the displacement-field-driven phase diagram: 
a pure spin shift current with spin-degenerate resonances in the layer-antiferromagnetic state; 
a spin-polarized shift current with spin-split resonances in the ferrimagnetic regime; 
and a pure charge shift current with a single resonance in the quantum valley Hall state. 
These giant, spectrally sharp resonances are readily tunable in direction, magnitude, resonance energy, and spin polarization. 
Our findings establish correlated RG as a promising platform for generating and controlling 
spin currents through quantum geometry, 
opening new avenues for optospintronics and intelligent sensing.}
\end{abstract} 
\maketitle

\indent\textcolor{blue}{\em Introduction.}---%
Shift current is a second-order dc photocurrent generated by interband optical excitation in noncentrosymmetric materials~\cite{sipe2000second,young2012a,young2012b}.
Unlike conventional photovoltaic mechanisms that rely on built-in electric fields or carrier diffusion,
shift current is governed by the quantum geometry of optical transitions~\cite{morimoto2016,Cook2017,ahn2020prx,ahn2022natphys,gao2026rmp}.
It thus provides a direct optical probe of the underlying symmetries and wavefunction geometry of a quantum system. 
Most previous studies, however, have focused on structurally noncentrosymmetric systems, 
largely overlooking the role of interaction-driven electronic reconstruction in nonlinear optical responses. 
Meanwhile, spin-polarized shift (and injection) currents have been explored in materials with spin–orbit 
coupling (SOC)~\cite{bhat2005pure,kim2017shift,xu2021pure,lihm2022comprehensive} 
or/and magnetic atoms~\cite{young2013prediction,fei2021pt,dong2025crystal,yoshida2026quantization}. 
This raises a central question: 
Can correlated electronic phases in structurally centrosymmetric materials host intrinsic spin shift currents 
without SOC, and, if so, how can these currents be controlled?

Here, we predict an intrinsic spin shift current in rhombohedral graphene (RG)~\cite{ju2026rhombohedral},
demonstrating that correlated electronic phases enable optical spin-current generation without SOC. 
Upon increasing the perpendicular displacement field, the many-body ground state evolves from a layer-antiferromagnetic (LAF) insulator 
through a ferrimagnetic (FIM) insulator, before undergoing a first-order transition into a quantum valley Hall (QVH) insulator~\cite{zhang2011spontaneous,zhang2012distinguishing}.
This phase sequence is characteristic of RG and has been observed across different layer numbers~\cite{velasco2012transport,winterer2024ferroelectric,liu2024spontaneous,han2024correlated,xie2026magnetic,kumar2026superconductivity,li2026transdimensional,shi2020electronic};
it is exemplified below by the pentalayer case.
This evolution gives rise to a pure spin shift current with a spin-degenerate resonance
in the LAF state---a phenomenon not previously identified in other systems to the best of our 
knowledge---a spin-polarized shift current with spin-split resonances in the FIM regime, 
and a pure charge shift current with a spin-degenerate resonance in the QVH state. 
Moreover, these giant, sharp spin shift currents are tunable in resonance energy, direction, magnitude, and spin polarization, 
reflecting the interplay of band and quantum geometry with the symmetries of the three correlated phases. 
Our findings may open new avenues for optospintronics and intelligent sensing. 

\begin{figure}[b!]
\centering\includegraphics[width=0.97\linewidth]{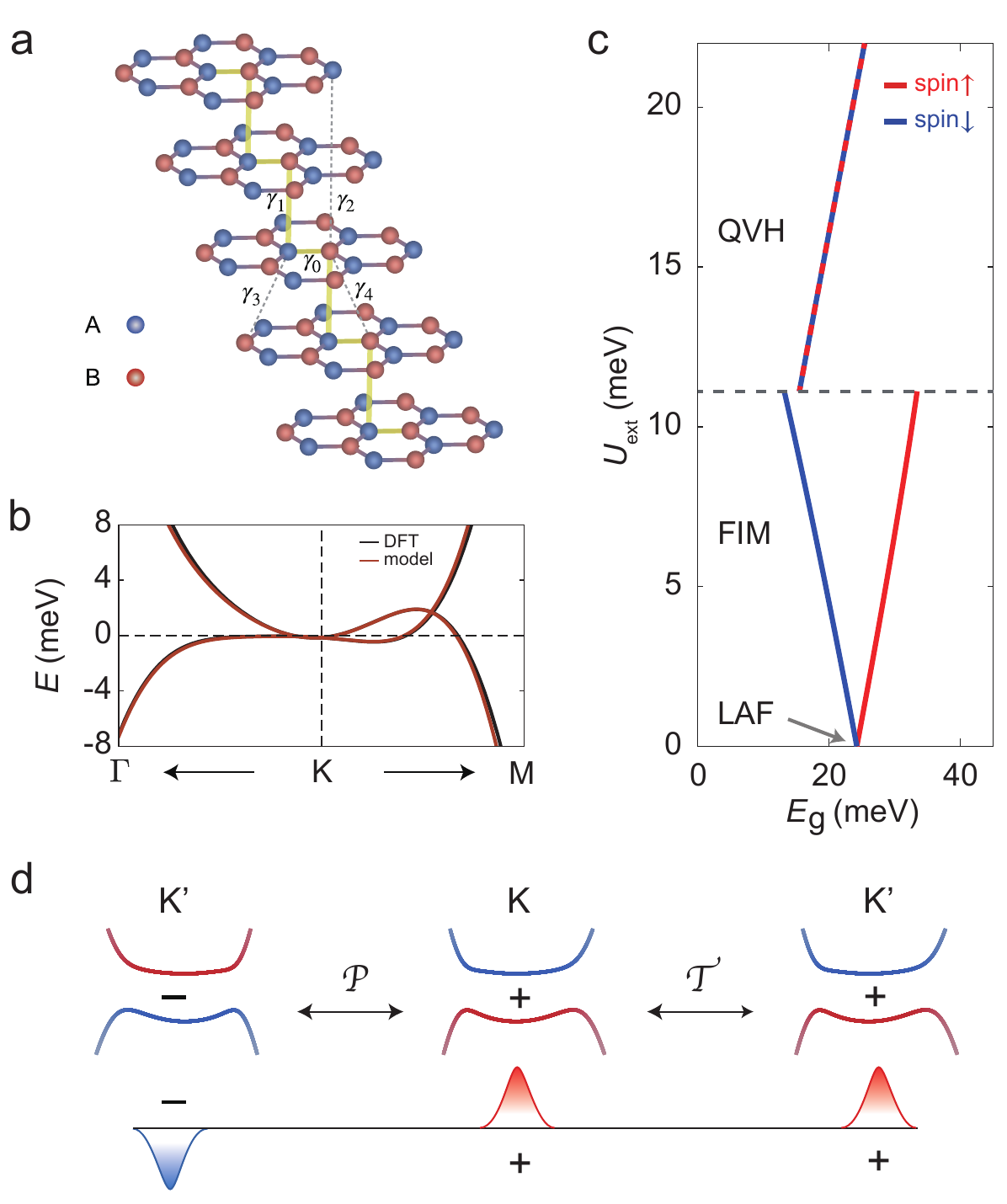}
\caption{{\bf Crystal structure, band structure, ground states, and shift currents in pentalayer RG.} 
(a) Crystal structure showing the A/B sublattices in each layer and the various hoppings from $\gamma_0$ to $\gamma_4$. 
The yellow lines highlight the SSH chain formed by the nearest-neighbor intralayer and interlayer couplings. 
(b) Low-energy electronic bands obtained from DFT calculations (red) and the effective model with DFT-informed parameters (blue). 
(c) Phase diagram of the LAF, FIM, and QVH states as a function of the interlayer potential $U_{\mathrm{ext}}$, 
together with the corresponding spin-resolved quasiparticle band gaps at the $K/K'$ points obtained from 
self-consistent Hartree--Fock calculations. The dashed line indicates a first-order quantum phase transition. 
(d) Schematics illustrating the dependence of the shift current on the valley index and the sign of the band gap 
(equivalently, the which-layer polarization), 
as well as the symmetry relations under inversion (${\mathcal{P}}$) and spinless time reversal (${\mathcal{T}}$).}
\label{fig1}
\end{figure}

\begin{table*}[t!]
\caption{Symmetries reduced and related, spin ($s$) and valley ($\tau$) resolved order-parameter mass $m_{\tau}^{s}$ 
and shift conductivity tensor element $\sigma_{\tau}^s$ of the LAF, FIM, and QVH states in charge-neutral RG. 
The considered discrete symmetries are their spinless versions, except the additional spinful time-reversal symmetry ${\mathcal{\bar T}}$.}
\label{tab:summary}
\centering
\renewcommand{\arraystretch}{1.8}
\setlength{\tabcolsep}{7pt}
\begin{tabular*}{\textwidth}{@{\extracolsep{\fill}} c c c c c @{}}
\hline\hline
Phase & Continuous symmetry & Discrete symmetry & Order parameter & Shift conductivity \\
\hline
LAF 
& $U(1)_{s}$,\;\;$U(1)_{\tau}$
& $\mathcal{T}$,\;\;$\mathcal{C}_3$,\;\;$\mathcal{M}_x$,\;\;$\mathcal{P}\mathcal{\bar T}$
& $m_{\tau}^{s}=m_{\bar\tau}^{s}=-m_{\tau}^{\bar s}$
& $\sigma_{\tau}^{s}=\sigma_{\bar\tau}^{s}=-\sigma_{\tau}^{\bar s}$ \\

FIM
& $U(1)_{s}$,\;\;$U(1)_{\tau}$
& $\mathcal{T}$,\;\;$\mathcal{C}_3$,\;\;$\mathcal{M}_x$
& $m_{\tau}^{s}=m_{\bar\tau}^{s}\neq \pm m_{\tau}^{\bar s}$
& $\sigma_{\tau}^{s}=\sigma_{\bar\tau}^{s}\neq \pm\sigma_{\tau}^{\bar s}$ \\

QVH
& $SU(2)_{s}$,\;\;$U(1)_{\tau}$
& $\mathcal{T}$,\;\;$\mathcal{C}_3$,\;\;$\mathcal{M}_x$,\;\;$\mathcal{\bar T}$
& $m_{\tau}^{s}=m_{\bar\tau}^{s}=m_{\tau}^{\bar s}$
& $\sigma_{\tau}^{s}=\sigma_{\bar\tau}^{s}=\sigma_{\tau}^{\bar s}$ \\
\hline\hline
\end{tabular*}
\end{table*}

\indent\textcolor{blue}{\em Model and phase diagram.}---%
In rhombohedral stacking~\cite{koshino2009trigonal,zhang2010band} (Fig.~\ref{fig1}a), the B sublattice of each upper layer lies directly above the A sublattice of the adjacent lower layer, 
giving rise to the strongest interlayer hopping $\gamma_{1}$. At the Dirac points, 
the effective intralayer hopping $\gamma_{0}$ vanishes due to destructive interference, 
realizing an ideally dimerized topological phase described by the Su--Schrieffer--Heeger (SSH) model~\cite{ju2026rhombohedral}. 
The resulting two zero modes, localized on the top-A and bottom-B sublattices, 
form the low-energy basis. Their effective coupling via virtual hopping processes involving the interlayer dimers 
produces a $\pm p^N$ band touching with a divergent density of states and 
topological winding numbers $\pm N$ for $N$-layer RG~\cite{zhang2011spontaneous}.
Weaker remote hoppings $\gamma_{2,3,4}$ split this higher-order band touching into multiple linear, gapless Dirac cones 
while preserving the total winding number~\cite{koshino2009trigonal,zhang2010band}.
Figure~\ref{fig1}b shows that our effective model with density functional theory (DFT)-informed parameters (Methods) 
accurately reproduces the DFT band structure, capturing the characteristic band features.

Within this model, we incorporate electron–electron interactions and apply a  
self-consistent Hartree--Fock approach (Methods) to obtain the RG phase diagram as a function of 
the interlayer potential $U_{\mathrm{ext}}$ between the top-layer A and bottom-layer B sublattices. 
Figure~\ref{fig1}c shows the phase diagram for pentalayer RG. 
At $U_{\mathrm{ext}}=0$, the two spin species spontaneously polarize onto opposite outermost layers, 
acquiring quasiparticle gaps of equal magnitude but opposite signs, forming a LAF state. 
As $U_{\mathrm{ext}}$ increases, one spin-resolved gap increases while the other decreases, 
driving the system into a FIM regime. This evolution continues until a first-order quantum phase transition, 
across which the two spin species become degenerate and 
the spinful time-reversal (${\mathcal{\bar T}}$) symmetry is restored, 
yielding the QVH (or fully layer-polarized) state. Throughout all three phases, 
the two valleys exhibit identical behavior, preserving spinless time reversal (${\mathcal{T}}$) symmetry. 
The calculated magnitudes and field dependence of the spin-resolved gaps 
are in excellent agreement with recent photocurrent measurements~\cite{kim2026electrically},
while the first-order transition has been confirmed by nano-SQUID-on-tip imaging~\cite{dutta2026thermodynamic}.
This phase diagram is characteristic of RG~\cite{zhang2011spontaneous,zhang2012distinguishing}  
and has been observed across different layer numbers~\cite{velasco2012transport,winterer2024ferroelectric,liu2024spontaneous,han2024correlated,xie2026magnetic,kumar2026superconductivity,li2026transdimensional,shi2020electronic}. 
Table~\ref{tab:summary} summarizes the key results for the three phases. 

\indent\textcolor{blue}{\em Symmetry analysis.}---%
Next, we use the symmetries of the three phases to determine the allowed forms of shift current in each.
First, because the SOC is negligibly small, and because the magnetic phases are collinear, 
the two spin species are neither hybridized nor coherent, and thus we can restrict to {\em spinless} symmetries. 
The three phases all respect the in-plane threefold rotational symmetry $\mathcal C_{3z}$.  
This reduces the third-rank nonlinear conductivity tensor $\bm\sigma$ related to shift current to two independent elements~\cite{ma2022intelligent}.
Furthermore, the extra mirror symmetry $\mathcal M_x$, which flips $K/K'$ valleys but preserves A/B sublattices,
trivializes any element of $\bm\sigma$ with an odd number of $x$ indices.
These symmetries leave only one nontrivial, independent element:
\begin{equation}
\sigma_{y,yy} = -\sigma_{y,xx} = -\sigma_{x,yx} = -\sigma_{x,xy}.\label{eq:tensor_relation}
\end{equation}

\begin{figure*}[t!]
\centering\includegraphics[width=0.99\linewidth]{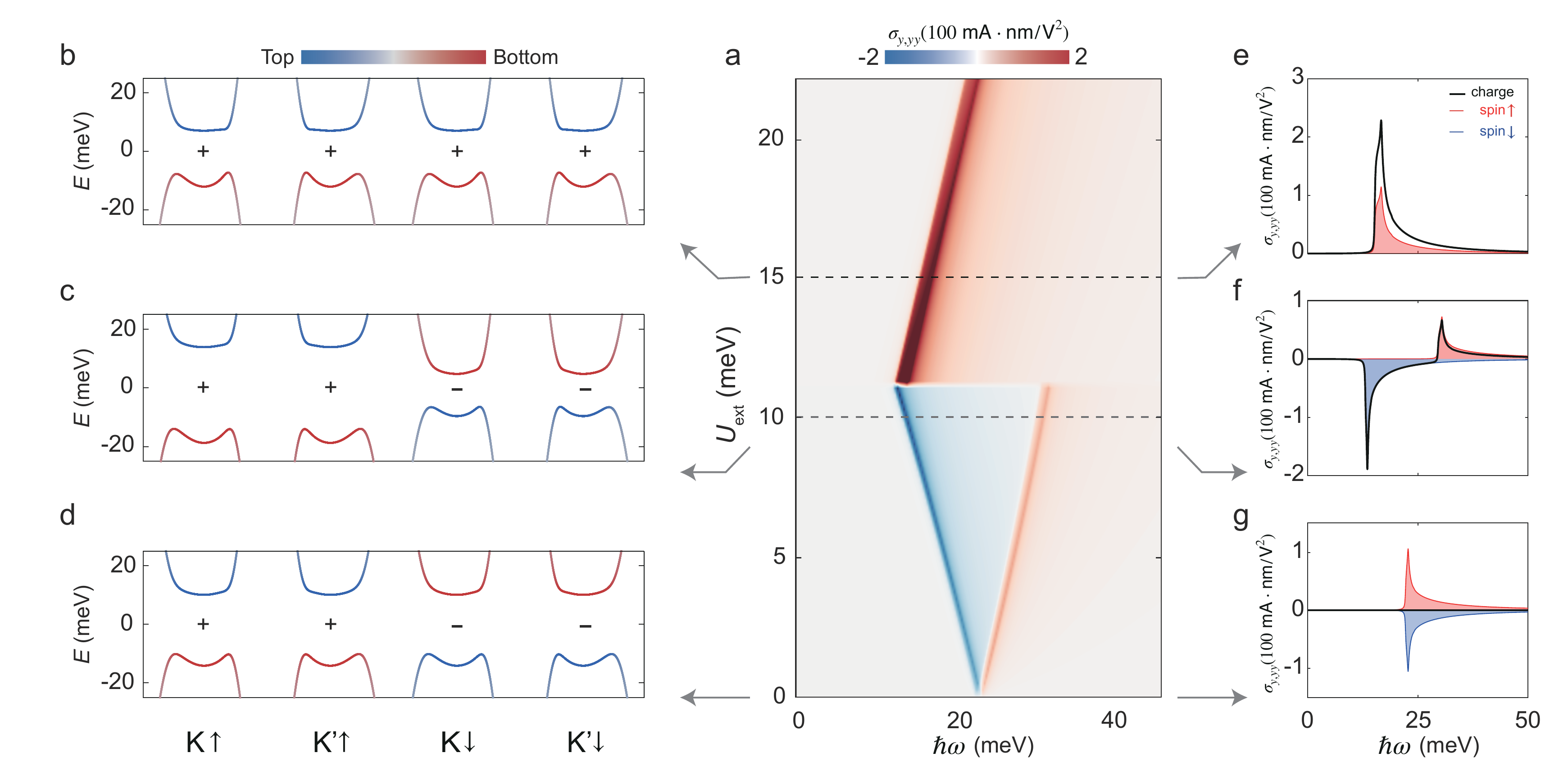}
\caption{{\bf Field-dependent charge and spin shift-current generation in pentalayer RG.}
(a) Total $\sigma_{y,yy}$ as a function of photon energy $\hbar\omega$ and interlayer potential $U_{\rm ext}$. 
The three dashed lines mark the representative QVH, FIM, and LAF cases examined in the side panels. 
The color scale distinguishes the top (blue) and bottom (red) layer polarizations. 
(b)–(d) Low-energy Hartree-Fock quasiparticle bands for the QVH, FIM, and LAF cases marked in (a).
(e)–(g) $\sigma_{y,yy}$ for the total charge (black), spin-$\uparrow$ (red), and spin-$\downarrow$ (blue) channels, 
demonstrating that the QVH, FIM, and LAF regimes can be resonantly excited to generate  
charge, spin-polarized, and pure spin shift currents, respectively.}\label{fig2}
\end{figure*}

Second, the absence of valley coherence in the three phases, 
together with the fact that inter-valley scattering in high-quality graphene devices is negligible~\cite{castroneto2009electronic},
renders the valley a good quantum number. This allows us to examine the spin ($s$) and valley ($\tau$) 
resolved $\sigma_{y,yy}$, denoted by $\sigma_{\tau}^{s}$. 
Under spatial inversion, the valley index is flipped, the mass term ($m$) switches sign, and the shift current reverses direction. 
Under time reversal, the valley index is also flipped, whereas the mass term and the shift current remain intact. 
Moreover, given the orbital nature of shift current and the absence of spin mixing in the three phases, 
$\sigma_{\tau}^{s}$ has no explicit spin dependence. 
The above three results dictate, respectively, 
\begin{equation}
\sigma_{\tau}^{s}(m)=-\sigma_{\bar\tau}^{s}(-m)=\sigma_{\bar\tau}^{s}(m)=\sigma_{\tau}^{\bar s}(m),\label{eq:valley_relation}
\end{equation}
as illustrated in Fig.~\ref{fig1}d.

Applying Eq.~(\ref{eq:valley_relation}) to the QVH state, where the mass term is spin-valley independent, 
the four species have equal contributions to the charge shift current. 
For the LAF state, the mass term is valley-independent but takes opposite values for the two spin species, 
which in turn contribute oppositely to the shift current. 
This implies, remarkably, that a pure spin shift current is naturally allowed in the intrinsic ground state 
of RG, which is a spin-orbit-free carbon crystal, 
with the charge shift current being forbidden. 
For the FIM state, the mass term takes not only opposite signs but also different magnitudes for the two spin species. 
It follows that the shift-current contributions from the two spin species do not cancel each other, 
allowing the charge and spin shift currents to coexist. 
Table~\ref{tab:summary} summarizes the symmetry analysis and key findings presented above.

Finally, we point out that the injection currents vanish in all three phases. 
The $\mathcal C_{3z}$ symmetry forbids the non-magnetic injection current induced by a circularly polarized light~\cite{ma2022intelligent}.
Because the SOC is negligibly small, and because the magnetic phases are collinear, 
the spinless time-reversal symmetry is present and forbids the magnetic injection current induced by linearly polarized light. 
Our numerical calculations have reached the same conclusion. 
Therefore, we focus on the longitudinal shift current in the $\sigma_{y,yy}$ channel hereafter. 

\begin{figure*}[t!]
\centering\includegraphics[width=0.93\linewidth]{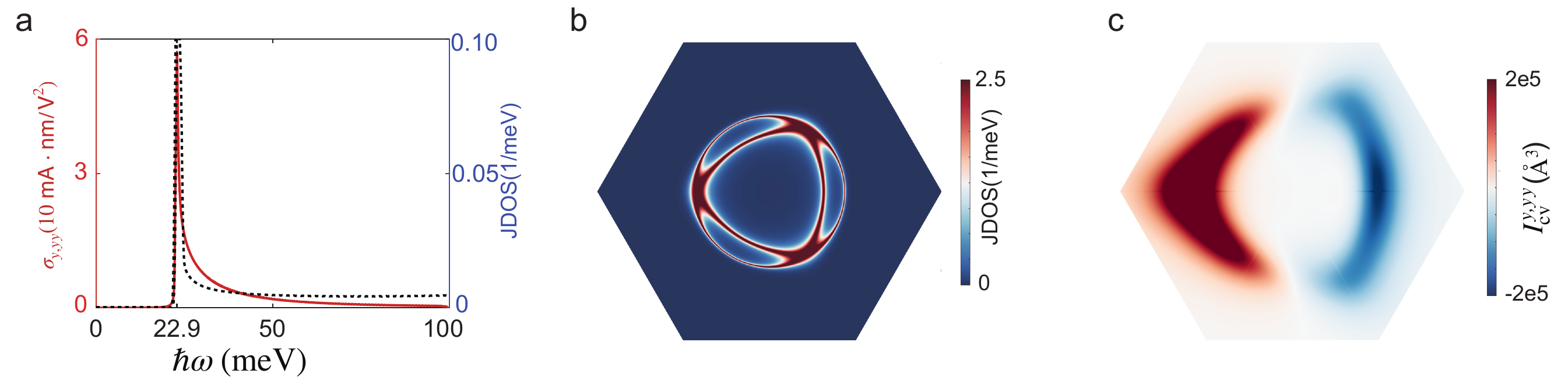}
\caption{{\bf Microscopic origin of sharp, giant shift-current resonances in pentalayer RG.} 
(a) Shift-current spectrum $\sigma_{y,yy}(\omega)$ and JDOS for the LAF state, 
both exhibiting a sharp, giant resonance at $22.9$~{meV}. 
(b) $\mathbf{k}$-resolved JDOS at the resonance energy, 
featuring three saddle points along the interband-transition contour. 
(c) $\mathbf{k}$-resolved two-state quantum-metric connection, defined in Eq.~(\ref{eq:I}), 
exhibiting a pronounced peak at one of the saddle points identified in (b). 
In (a)--(c), only one spin-valley species is considered, 
and the plotted $\mathbf{k}$-space region is restricted to the vicinity of the $K$ point.}\label{fig3}
\end{figure*}

\indent\textcolor{blue}{\em Tunable shift currents.}---%
To demonstrate how the charge and spin shift currents manifest in the nonlinear optical response spectra of the Hartree-Fock quasiparticle bands, 
we calculate $\sigma_{y,yy}$ for each spin species using the two-band formula:
\begin{gather}
\sigma_{y,yy}(\omega)=
\frac{\pi e^3}{\hbar^2}
\int_{\rm BZ}
\frac{d^2k}{(2\pi)^2}
I_{cv}^{y,yy}(\mathbf k)
\delta\!\left(\omega_{cv}(\mathbf k)-\omega\right),\label{eq:sigma}\\
I_{cv}^{y,yy}(\mathbf k)=
R_{cv}^{y}(\mathbf k)\left|r_{cv}^{y}(\mathbf k)\right|^2.
\label{eq:I}
\end{gather}
where $r_{cv}^{y}$ is the interband Berry connection, $R_{cv}^{y}$ is the shift vector (Methods), 
and $\hbar\omega_{cv}(\mathbf k)$ is the direct quasiparticle band gap. 
Physically, the response is governed by the two-state quantum-metric connection~\cite{ahn2022natphys,avdoshkin2025multistate},
i.e., the product of the optical transition probability $\left|r_{cv}^{y}(\mathbf k)\right|^2$ 
and the gauge-invariant electronic displacement $R_{cv}^{y}(\mathbf k)$.

Figure~\ref{fig2}a shows the calculated total $\sigma_{y,yy}$ as a function of photon energy $\hbar\omega$ 
and interlayer potential $U_{\rm ext}$. This photoresponse map exhibits three characteristic features. 
First, sharp peaks with giant amplitudes emerge when $\hbar\omega$ matches the spontaneous gaps revealed in Fig.~\ref{fig1}c, 
whereas $\sigma_{y,yy}$ vanishes exponentially away from resonance. 
Second, in the QVH regime, there is only one resonance, which blueshifts with increasing $U_{\rm ext}$. 
Owing to the time-reversal symmetries listed in Table~\ref{tab:summary}, 
the gap structures are identical across the four species,  
and the calculated $\sigma_{y,yy}$ is spin independent, 
as shown in Figs.~\ref{fig2}b and~\ref{fig2}e for $U_{\rm ext}=15~\mathrm{meV}$.
Moreover, increasing $U_{\rm ext}$ enhances the layer polarization and enlarges the band gap, 
thereby increasing the resonant frequency. 
(The charge shift current was previously studied in noninteracting trilayer RG 
with a band gap one to two orders of magnitude larger than our THz energy scale~\cite{postlewaite2024quantum}.)

Third, in the FIM regime below the first-order transition, two resonances emerge:
the higher-frequency one blueshifts whereas the lower-frequency one redshifts with increasing $U_{\rm ext}$.
Both the calculated gaps and $\sigma_{y,yy}$ take opposite signs and different magnitudes for the two spin species, 
as shown in Figs.~\ref{fig2}c and~\ref{fig2}f for $U_{\rm ext}=10~\mathrm{meV}$. Consequently, 
the charge shift current becomes fully spin polarized near one resonance, 
and its polarization can be reversed by tuning the photon energy to the other resonance. 
This behavior is consistent with the broken spinful $\mathcal{\bar T}$ symmetry 
and preserved spinless $\mathcal{T}$ symmetry summarized in Table~\ref{tab:summary}. 
However, at $U_{\rm ext}=0$, the LAF state is fully compensated, as shown in Figs.~\ref{fig2}d and~\ref{fig2}g, 
consistent with the $\mathcal{P\bar T}$ symmetry (Table~\ref{tab:summary}).
The two resonances therefore merge, and the charge shift current vanishes identically, 
whereas a pure spin shift current is readily accessible. 
     
Evidently, the interlayer potential, or equivalently the displacement field in experiments, reorganizes the signs, 
resonance frequencies, and spectral weights of the shift-current contributions from the two spin species.  
The evolution shown in Fig.~\ref{fig2}a provides a direct spectroscopic fingerprint 
of the field-dependent correlated ground state of RG. 
Spin-degenerate opposite-sign responses identify the LAF state, 
spin-split opposite-sign resonances characterize the FIM state, 
and a single spin-degenerate resonance signals the QVH state. 

\indent\textcolor{blue}{\em Microscopic origin of sharp, giant resonance.}---%
To uncover the microscopic origin of the sharp and giant band-edge response, 
we take the zero-field LAF state as a representative case. 
First, broken inversion symmetry and trigonal warping allow nonzero $\sigma_{y,yy}$. 
In particular, the $K/K'$ points would become emergent inversion centers in the absence of trigonal warping~\cite{sukhachov2026vortex}.
(The role of trigonal warping is similar to that in the anomalous superconducting diode effect~\cite{yoon2026quarter}.)
Second, the reconstructed band edges are extremely flat and host saddle points 
connecting three mini-pockets.  As shown in Fig.~\ref{fig3}a, 
the joint density of states (JDOS) diverges slightly above the interband threshold, 
coinciding with the peak in $\sigma_{y,yy}$.   
Figure~\ref{fig3}b shows the $\mathbf{k}$-resolved JDOS at the resonant photon energy,  
$\hbar\omega=22.9~\mathrm{meV}$, for a single spin-valley species. 
The resonant interband-transition contour passes directly through the three saddle points. 
Figure~\ref{fig3}c shows the $\mathbf{k}$-resolved two-state quantum-metric connection, 
$I_{cv}^{y,yy}(\mathbf k)$, defined in Eq.~(\ref{eq:I}). 
Its magnitude is largest near one of the saddle points identified in the JDOS map. 

Thus, the JDOS and two-state quantum geometry cooperate to enhance $\sigma_{y,yy}$ near resonance.
Moreover, the quasiparticle band gaps of the four species determine 
the resonant frequencies and the spin and/or charge character of the shift current. 
At higher photon energies, the influence of the spontaneous gaps becomes less pronounced; for example, 
the quasi-electrons and quasi-holes involved in interband transitions become more inversion (or layer) symmetric.
Fundamentally, inversion symmetry is broken by electron-electron interactions (and by an applied displacement field in the QVH/FIM regimes), 
in contrast to the structural inversion-symmetry breaking in graphene moirés and ferroelectrics, 
where the bulk photovoltaic effect is broadband~\cite{ma2022intelligent,young2012a}.

\indent\textcolor{blue}{\em Discussion.}---%
We have predicted a spin-degenerate spin shift current in the LAF state, spin-split resonances in the FIM regime, 
and a single charge resonance in the QVH state of charge-neutral RG. 
While finite temperature, disorder, and beyond-Hartree--Fock correlations might modify the quantitative results, 
the symmetry-enforced cancellation and addition rules, as well as  
the discontinuous optical reconstruction across the FIM--QVH transition, are expected to remain robust. 
Extending this study to the full phase diagram is an intriguing direction for future work~\cite{ju2026rhombohedral}. 

Remarkably, the spin shift current uncovered here is highly tunable, with multiple degrees of control extending beyond its resonance energy.
Reversing the displacement field reverses the direction of the spin current, 
while its magnitude depends on the linear polarization state of the incident light, $\theta$, 
through a characteristic $\cos 2\theta$ dependence~\cite{ma2022intelligent,borodin2026terahertz}.
Furthermore, in the parent LAF state, the spin quantization axis is perpendicular to an applied weak Zeeman field~\cite{zhang2012distinguishing}, 
providing a means of controlling the spin polarization with an external magnetic field.

The spin shift current offers several attractive features for applications. 
As an intrinsic optical response, 
it enables direct optical generation of spin currents without requiring electrical spin injection. 
Its quantum-geometric origin further distinguishes it from conventional drift- and diffusion-driven spin transport. 
Moreover, the intrinsically weak spin–orbit coupling in graphene may suppress spin relaxation, 
potentially enabling long-lived spin currents.  
The absence of bias-driven charge transport may also help reduce Joule heating, 
while the ultrafast optical response offers opportunities for terahertz (or far-infrared) optospintronics.
Conversely, the giant, sharp, and gate-tunable light–matter interaction may also enable intelligent optical sensing~\cite{yuan2023geometric},
either to extract the electronic properties of RG or to characterize the optical properties of incident light. 
  
Finally, we note two recent experimental developments. 
The charge shift current predicted in the QVH regime has been observed in bilayer graphene 
using cryogenic, polarization-sensitive terahertz microscopy with deep-subwavelength resolution~\cite{borodin2026terahertz}.
A related spectroscopic fingerprint in the linear-response regime, 
analogous to the field-dependent spectral resonances predicted here in the nonlinear regime, 
has also been observed in pentalayer graphene using synchrotron-based Fourier-transform infrared photocurrent spectroscopy~\cite{kim2026electrically}.

\indent\textcolor{blue}{\em Acknowledgements.}---%
F.Z. was supported by the US Department of Energy (DOE) under grant number DE-SC0026583. 
J.L. was supported by the Welch Foundation under grant number AT-2264-20250403. 
P.P. was supported by the US National Science Foundation (NSF) under grant number DMR-2414726. 
C.Y. was supported by the US NSF under grant number DMR-2324033. 
F.X. was supported by the US Army Research Office (ARO) under grant number W911NF261A115. 
We acknowledge the Texas Advanced Computing Center (TACC) for providing supercomputing resources.

\bibliography{ref}

\end{document}